%% file: main.tex
\documentclass[journal]{IEEEtran}
\PassOptionsToPackage{hyphens}{url}

\usepackage{amsmath}
\usepackage{amssymb}
\usepackage{graphicx}
\usepackage{booktabs}
\usepackage{tabularx}
\usepackage{tikz}
\usepackage{xspace}
\usepackage{siunitx}
\usepackage{enumitem}
\usepackage[normalem]{ulem}
\usepackage{algorithm}
\usepackage{algorithmic}

\IEEEoverridecommandlockouts
\usepackage{subcaption}
\usepackage{microtype}
\usepackage{url}
\usepackage{hyperref}

\newcolumntype{Y}{>{\raggedright\arraybackslash}X}

\graphicspath{{figs/}}

\newcommand{\doweaccept}[1]{#1}

\AtBeginDocument{\setlength{\textfloatsep}{3pt plus 2pt minus 2pt}}

\newcommand{\papername}{KAIROS\xspace}

\makeatletter
\def\@IEEENORMtitlevspace{0pt}%
\def\@IEEEMINtitlevspace{0pt}%
\makeatother

\begin{document}

\title{An {AI}-Native Multi-Agent Resource Provisioning Framework for Right-Sizing Agentic {AI} Workloads on {Kubernetes}}

\author{Jinghua~Wang\textsuperscript{1},
Asser~Tantawi\textsuperscript{2},
Vishakha~Ramani\textsuperscript{2},
Srinivasan~Parthasarathy\textsuperscript{2},
Alaa~S.~Youssef\textsuperscript{2},
Chen~Wang\textsuperscript{2},
Yue~Zhu\textsuperscript{2},
Fabio~Oliveira\textsuperscript{2},
Tamar~Eilam\textsuperscript{2},
Jiaxi~Li\textsuperscript{1},
Klara~Nahrstedt\textsuperscript{1},
and~Deming~Chen\textsuperscript{1}\\
\textsuperscript{1}University of Illinois Urbana-Champaign, \textsuperscript{2}IBM Research}

\maketitle
\pagestyle{empty}
\thispagestyle{empty}

\begin{abstract}
Agentic AI workloads for coding, math, and science are increasingly hosted as long-running pods on GPU-based Kubernetes (K8s) clusters, where a CPU- and DRAM-side harness holds the tools and the loop runtime, driving rounds that alternate tool execution with GPU-side LLM inference. Each job's footprint fluctuates between CPU-heavy tool phases and GPU-heavy LLM inference, and varies across prompts and runs. Because new tasks have no exact usage history to size from, users declare heavily inflated compute resource needs to be safe. The resulting over-provisioning wastes cluster energy and, under heavy cluster load, strands schedulable pods in the pending queue, lowering job completion throughput. We present \papername, a four-agent K8s plugin compatible with llm-d that addresses over-provisioning through vertical autoscaling: it right-sizes harness pods at creation before scheduling, predicts resource demand by reading the workload's source code, refines the estimates with live monitoring, and steers with LLM-driven agentic event graph search. Real-world experiments on a GPU cluster show that, against the best baseline on each metric, \papername saves 24.3\% of total cluster energy at low load and \doweaccept{9.5\%} at high load, while improving job completion throughput by 1.16x and 2.19x. \doweaccept{In a throughput-priority mode that keeps worker nodes in service instead of moving them to low-power states, \papername lifts job completion throughput to 2.58x while spending 24.5\% more energy than the best baseline.}
\end{abstract}

\vspace{-0.2cm}

\input{1_introduction}
\input{2_motivation}
\input{3_method}
\input{4_implementation}
\input{5_evaluation}
\input{6_relatedwork}
\input{7_conclusion}

{
\setlength{\emergencystretch}{2em}
\bibliographystyle{IEEEtran}
\bibliography{references}
}

\clearpage

\input{appendix/appendix_steering}
\input{appendix/appendix_powercycle}
\input{appendix/appendix_degrade}
\input{appendix/appendix_future}

\end{document}

%% file: 1_introduction.tex
\section{Introduction}
\label{sec:intro}

The emergence of ChatGPT in late 2022 \cite{chatgpt} shifted the center of cloud computing from stateless web services toward large language models (LLMs), and the shift is now moving from multi-turn chatting to agentic AI. Reasoning LLMs such as OpenAI's o1 \cite{o1} and DeepSeek-R1 \cite{deepseekr1} made multi-step inference time thinking practical, while a rapidly maturing ecosystem of LLM orchestration frameworks, including AutoGen \cite{autogen}, CrewAI \cite{crewai}, and LangGraph \cite{langgraph}, together with production agent systems such as OpenAI Codex \cite{codex}, Claude Code \cite{claudecode}, DeepSeek Harness \cite{harness}, and Muse agents \cite{muse}, has driven autonomous agents into real use. These agents span the AI for Coding/Math/Science applications we study: for Coding, automated software engineering \cite{sweagent} and evolutionary code optimization \cite{alphaevolve,openevolve}; for Math, equation discovery \cite{llmsr, llmsrbench}, theorem proving \cite{leandojo, leanagent}, and tool-integrated mathematical reasoning \cite{tora}; for Science, computational fluid dynamics \cite{cfdllmbench,foamagent}, chemical and materials discovery \cite{chemcrow}, and automated scientific experimentation \cite{discoveryworld}. An agentic job couples an LLM inference engine, served by vLLM \cite{vllm} or SGLang \cite{sglang} on the GPU, with an agent harness driving external tools and simulators in a loop on the CPU and memory side. Both inference and harness are increasingly hosted on GPU-based cloud datacenters \cite{claudecodeweb,agentsapi}. Unlike a chatbot reply, an agentic AI job is a long-running computation whose compute resource footprint fluctuates highly between CPU-heavy and GPU-heavy phases, a pattern today's cloud resource managers are not designed for. Datacenter electricity consumption, which reached 485\,TWh in 2025 and grew 17\% that year, faces accelerating pressure from such AI workloads \cite{IEA2026}.

In modern GPU datacenters, K8s has become the dominant platform for hosting agentic AI workloads. K8s supplies the primitives these long-running jobs rely on: containers package the agent software stack for easy dependency management; pods expose the heterogeneous CPU, memory, GPU, and disk storage resources an AI agent needs; K8s deployments with health probes give automated failure recovery. On top of these primitives, operators such as llm-d \cite{llmd} and AIBrix \cite{aibrix} complete a K8s-native LLM serving stack with load-aware autoscaling. The K8s resource provisioning model is declarative: every workload (pod, job, deployment, etc.) declares CPU, memory, and GPU requests and limits, and provisioning splits into horizontal autoscaling, which changes pod replica count according to real-time cluster load levels \cite{hpa}, and vertical autoscaling (or right-sizing), which adjusts per-pod compute resource requests and limits to actual need (VPA \cite{vpa}). Both are essential, as Google's Autopilot \cite{autopilot} showed at scale.

However, neither of today's resource provisioning is designed for agentic AI workloads, and the misfit is structural rather than incremental. Existing horizontal autoscaling solutions mostly target GPU: they schedule and route LLM inference requests or autoscale and reconfigure GPU inference engines through factors including request queue depth, KV cache pressure, GPU hardware occupancy, or LLM architecture, \doweaccept{and none right-sizes the harness pods whose tool-calling makes an agentic AI job CPU-bound} \cite{spotserve,serverlessllm, blitzscale,dynamollm,murakkab}. Existing vertical autoscaling solutions are monitoring based: starting from user declared resource requests, they rescale pods from either historical usage or current observed usage \cite{autopilot,vpa,resourcecentral} without reading a job's source code or manifest, and they mostly act only after the pod is scheduled, leaving the over-provisioned harness pods that need right-sizing to be scheduled stuck in long pending state.

We argue that right-sizing agentic AI workloads requires acting at pod creation before scheduling, primarily targeting the harness, and then monitoring and calibrating the decisions after the pods start. We present \textbf{\papername}, an AI-native multi-agent \textbf{K}8s plugin comp\textbf{a}t\textbf{i}ble with llm-d that continuously \textbf{r}es\textbf{o}lve\textbf{s} over-provisioning through four cooperating LLM agents:
{\setlength{\parskip}{0pt}
\begin{itemize}[leftmargin=1.2em,itemsep=0pt,parsep=0pt,topsep=0pt,partopsep=0pt]
  \item An Interface Agent (screening) that intercepts the harness pod creation and applies a precautionary right-sizing check before the pod is scheduled.
  \item A Planner Agent (prediction) that uses workload source-code analysis, optionally combined with real-time monitoring, to predict accurate resource needs.
  \item A Monitoring Agent (calibration) that queries the cluster monitoring stack to track per-pod resource usage in real time and flag over-provisioning.
  \item A Control Agent (steering) that steers the other three through an LLM-driven graph search whose edge weights include historical energy and job completion throughput changes.
\end{itemize}}
\papername challenges two widely held assumptions in today's engineering practice. The first is that the GPU sits at the center of resource provisioning for AI workloads: GPUs are scarce and expensive, and LLM serving research optimizes almost exclusively the GPU path \cite{vllm,sglang,distserve,dynamollm,murakkab}. The second is that monitoring-based right-sizing is good enough, with VPA as the state of the art (SOTA) \cite{vpa,autopilot,resourcecentral}. We find instead that many agentic AI workloads are CPU-bound, with LLM inference waiting for CPU-side tool-calling to complete, and that many harness pods are heavily over-provisioned, because a harness often contains new and unseen components, leaving users no historical usage to size from and falling back on inflated CPU and DRAM requests. CPU or DRAM, not the GPU, can be the bottleneck compute resource in agentic AI workloads; the over-provisioned harness pods that need right-sizing before they run are exactly those monitoring-based vertical autoscalers can never fix, since no resource usage history exists until a pod starts running.
Our contributions are:
{\setlength{\parskip}{0pt}
\begin{itemize}[leftmargin=1.2em,itemsep=0pt,parsep=0pt,topsep=0pt,partopsep=0pt]
  \item We observe more than 10x CPU resource over-provisioning when running real-world AI for Science/Math/Coding workloads and analyze why over-provisioning widely exists for these workloads (\S\ref{sec:motivation}).
  \item We show that resolving resource over-provisioning at pod creation matters much more than resolving it after the pod starts running: even a simple motivating example shows 2.5x higher job completion throughput (\S\ref{sec:mot-vpa}).
  \item We design and implement \papername, a four-agent K8s plugin that addresses over-provisioning through right-sizing harness pods at creation, refining the estimates with live monitoring, and steering the four agents with a new agentic event graph search algorithm (\S\ref{sec:design}, \S\ref{sec:impl}).
  \item To the best of our knowledge, \papername is the first work to systematically address compute resource over-provisioning through a multi-agent LLM approach.
  \item We evaluate \papername on a 3-node GPU cluster and show it saves 24.3\% total cluster energy at low load and \doweaccept{9.5\%} at high load while improving job completion throughput by 1.16x and 2.19x over previous SOTA (2.58x with power-state control disabled) (\S\ref{sec:eval}).
\end{itemize}}

%% file: 2_motivation.tex
\section{Background and Motivation}
\label{sec:motivation}

\subsection{Agentic LLM Workloads}
\label{sec:mot-workloads}

\begin{figure}[t]
  \centering
  \includegraphics[width=0.9\linewidth]{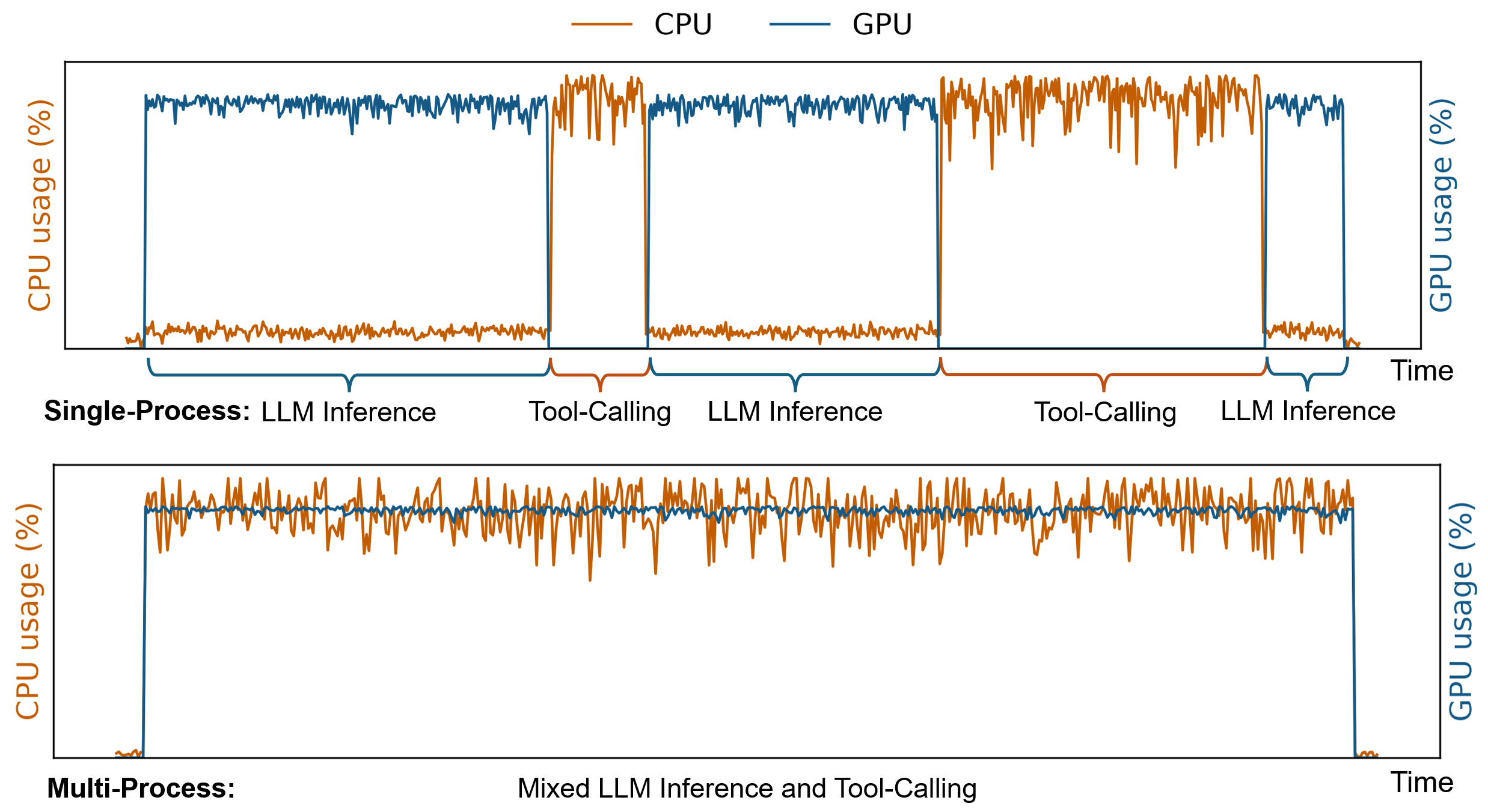}
  \caption{\doweaccept{Resource usage alternates in agentic AI workloads.} A single-process agent \doweaccept{loops between} CPU-bound tool-calling and GPU-bound inference phases; a multi-process agent overlaps many loops and sustains high utilization on both sides.}
  \label{fig:workload-patterns}
\end{figure}

An agentic LLM workload couples an LLM inference engine \cite{vllm,sglang} on the GPU with a harness on the CPU and DRAM side that owns the tools, simulators, and control loop. In K8s GPU clusters, a harness runs as a CPU-side pod that holds the per-session context, data, tool software stack, and loop runtime, together with their CPU and DRAM resources, while inference runs in GPU-side serving operators such as llm-d~\cite{llmd}. Because the agent alternates inference and tool-calling, its CPU and GPU usage oscillate in strict alternation, so neither is saturated: a single-process agent swings between a CPU-high phase running tools or simulators and a GPU-high phase running LLM inferences, while a multi-process agent overlaps many such loops at different phases, averaging the oscillation away and sustaining high demand on both sides, as in Figure~\ref{fig:workload-patterns}.

\begin{figure}[t]
  \centering
  \includegraphics[width=0.93\linewidth]{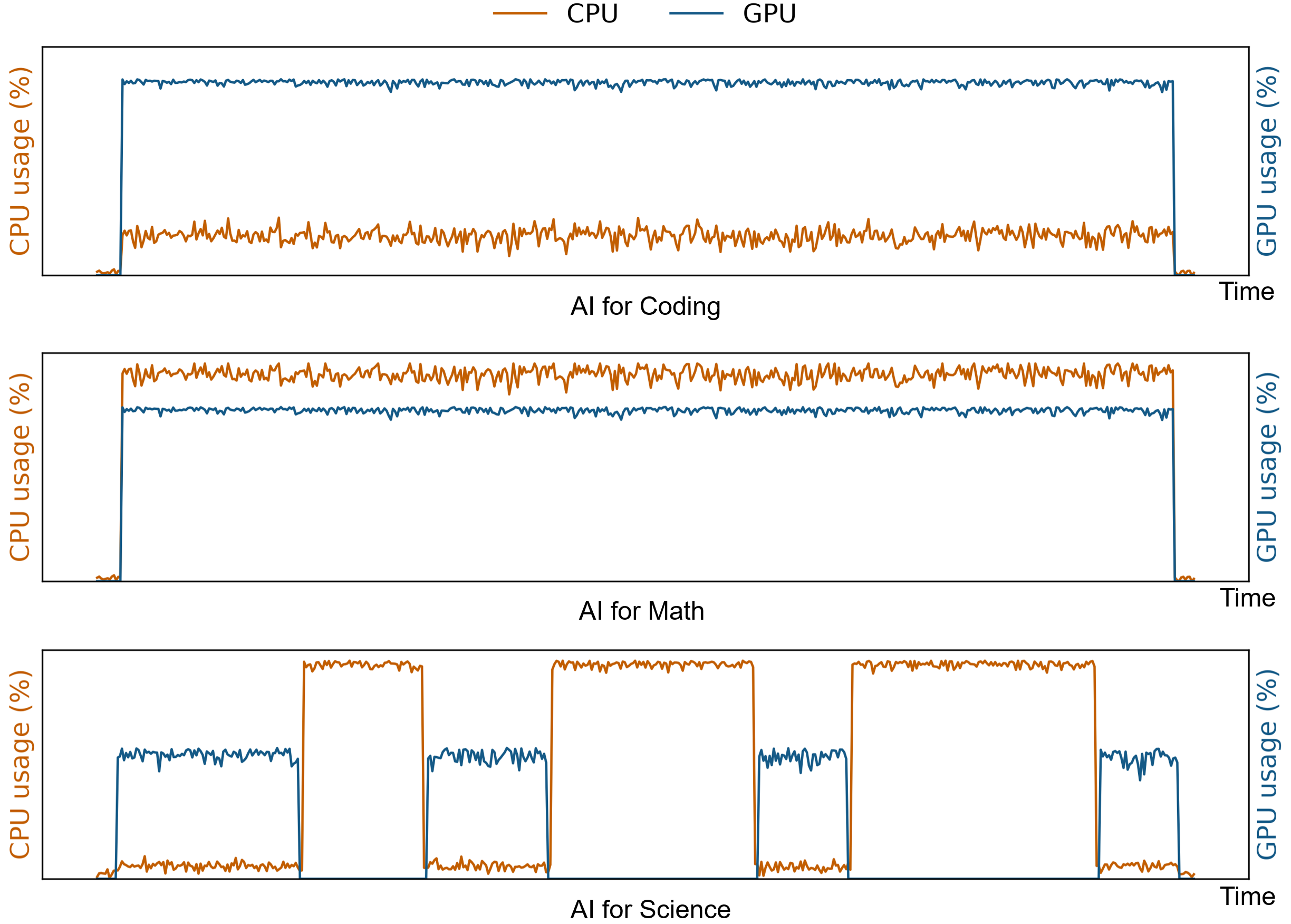}
  \caption{Profiles of one representative workload per family. \doweaccept{AI for Coding: OpenEvolve~\cite{openevolve} on circular packing keeps the GPU near saturation with low CPU; AI for Math: FunctionEvolve~\cite{functionevolve} on LLM-SRBench~\cite{llmsrbench} sustains both; AI for Science: Foam-Agent~\cite{foamagent} on CFDLLMBench~\cite{cfdllmbench} alternates between CPU-bound simulations and GPU-bound inference.} All profiles are simplified to show the trend.}
  \label{fig:workload-families}
\end{figure}

The three workload families of AI for Coding/Math/Science differ in this CPU-GPU alternation, as in Figure~\ref{fig:workload-families}. AI for Coding is typically multi-process, CPU-light, and GPU-saturated, because the harness keeps candidates in flight while incremental compilation and test runs stay computationally cheap. AI for Math is typically multi-process with a per-workload CPU-GPU split set by how much of the loop is symbolic computation versus search, from LLM-SR's light harness to FunctionEvolve's intense math-solver tool-calling. AI for Science is typically single-process, alternating between CPU-bound simulator runs and GPU-bound inference.

\subsection{Over-Provisioning in Agentic LLM Workloads}
\label{sec:mot-estimation}

In agentic LLM workloads, many pods are over-provisioned: a harness pod often requests several times the CPU and DRAM it actually needs for two reasons. First, the resource usage of an agentic LLM workload is genuinely hard to predict: the pattern varies across workload types (\S\ref{sec:mot-workloads}), across prompts (a ``think deeper'' versus a ``quick answer'' hint shifts LLM inference duration and the CPU-GPU split), and across runs (high-temperature decoding~\cite{openevolve,alphaevolve}, which generates diverse LLM solutions, changes workload length and the amount of work), so no static declaration made in advance is always accurate. Second, there is no resource usage history to refer to: agentic harnesses evolve fast~\cite{harness} and usually contain new software components unseen before, so no historical resource usage matches exactly the harness pod before it runs. Without accurate prediction or exact history, the safe declaration from human experts and coding-specialized LLMs is always inflated, which is why over-provisioning is widespread.

\begin{figure}[!ht]
  \centering
  \includegraphics[width=\linewidth]{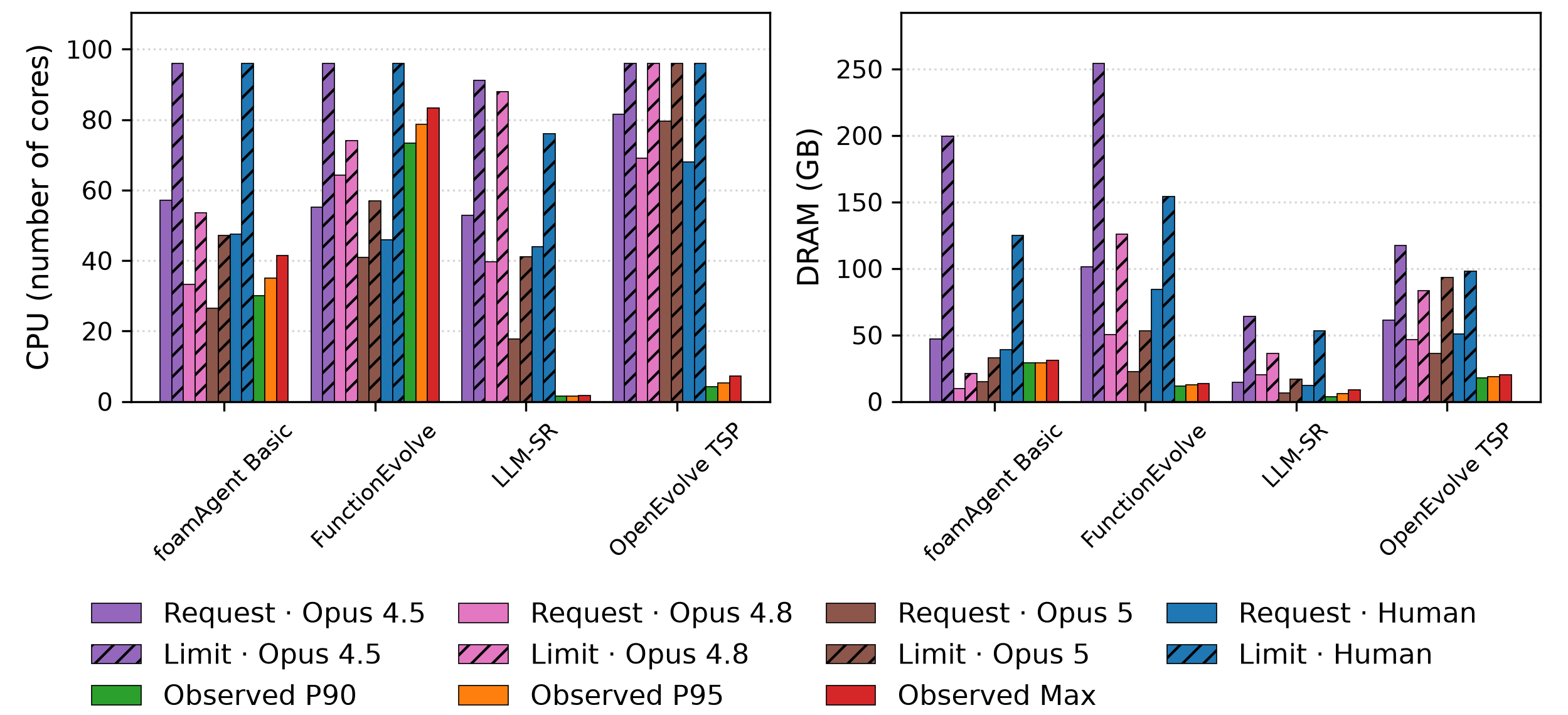}
  \caption{Estimated versus observed resource usage for four representative jobs: CPU (left) and DRAM (right) requests and limits declared by three coding-specialized LLMs and a human expert, \doweaccept{versus observed P90, P95, and peak usage}. \doweaccept{Many workloads are over-provisioned by more than 10x on CPU and 7x on DRAM.}}
  \label{fig:estimator-compare}
\end{figure}

Figure~\ref{fig:estimator-compare} confirms over-provisioning in agentic LLM workloads quantitatively. Against the observed P90 (the 90th percentile), P95, and peak usage of four representative job types, three coding-specialized LLMs (Claude Opus 4.5, 4.8, and 5) and a human expert declare CPU requests more than 10x above the CPU-light LLM-SR and OpenEvolve (on Traveling Salesman Problem, TSP), averaged over 10 jobs per job type. FunctionEvolve, however, is over-provisioned on DRAM but not on CPU, and no estimation from any coding-specialized LLM or human expert consistently matches the observed usage.

\subsection{Limitations of Monitoring-Based Right-Sizing}
\label{sec:mot-vpa}

Monitoring-based right-sizing is SOTA for modern request-based K8s service applications \cite{vpa,autopilot,resourcecentral}: requests of the same type in web services, streaming platforms, and databases consume almost the same amount of computational resources, making each deployment a homogeneous population with predictable aggregated usage, and resource usage estimation is doable and accurate \cite{firm,serverlesswild}. Agentic AI workloads are the opposite: they are coarse-grained, with pod-level runtime rather than a short request (\S\ref{sec:mot-workloads}), and over-provisioned declarations exert a disproportionate effect on cluster scheduling, producing over-provisioning-induced pending far longer than any web-serving-oriented right-sizing solution has ever encountered.

\begin{figure*}[t]
  \centering
  \includegraphics[width=\textwidth]{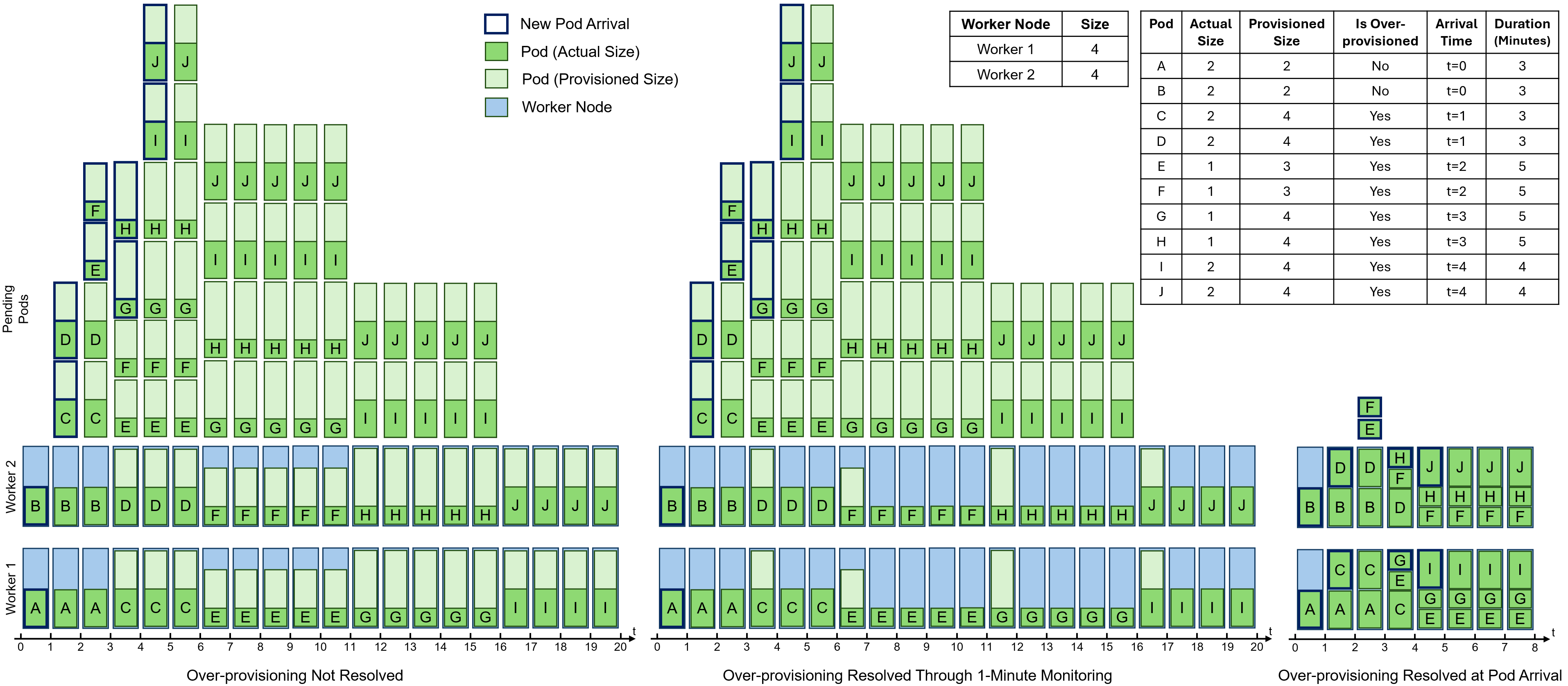}
\caption{Motivating \doweaccept{example}: Ten pods, A through J, arrive over four minutes on a two-worker cluster. \doweaccept{Each pod is drawn as a dark-green block of its actual size, extended by light green to its declared size.} Newly arrived pods are shown with bold outlines. Both no right-sizing and 1-minute monitoring-based right-sizing require 20 minutes to complete all ten pods, whereas right-sizing at pod arrival completes them in only 8 minutes, achieving a 2.5x improvement.}
  \label{fig:pending-timeline}
\end{figure*}

Over-provisioning-induced pending refers to a state in which a pod's actual resource demand would fit on a node, but its declared resource request exceeds the free capacity of every node, leaving the pod stuck in the pending queue, consuming no resources, producing no metrics, and delaying completion. This is what agentic harness pods on new tasks with unseen prompts suffer. These harness pods that need right-sizing before they run are exactly those monitoring-based vertical autoscalers can never fix, since no resource usage history exists until a pod starts running. Figure~\ref{fig:pending-timeline} illustrates this effect through a simplified example with a single integer resource category: two workers of four units each execute ten pods arriving over four minutes; monitoring-based right-sizing takes one minute to observe actual usage and there is no pod resource usage fluctuation; the first two pods declare their actual needs while the remaining eight over-declare by 2x-4x. The over-provisioning creates fragmentation that keeps pending pods unschedulable even where enough resource exists for their actual needs, and monitoring-based right-sizing acts only on running pods while the scheduler keeps placing by declared requests, leaving the cluster in suboptimal placement states. Monitoring-based right-sizing therefore takes the same 20 minutes as no right-sizing: each resize frees enough resources for a pending pod's actual demand, but not enough capacity to satisfy its over-provisioned request. Right-sizing at pod arrival, in contrast, cuts completion to 8 minutes, a 2.5x throughput improvement.

\subsection{Problem Statement}
\label{sec:mot-problem}

Agentic jobs arrive with exact resource usage patterns unknown until they run, and the resource request each job declares at admission can be inaccurate. Each job runs as one pod whose CPU and DRAM carry the harness, and draws inference from the LLM serving backends already deployed in the K8s GPU datacenter and shared across all jobs. Multiple LLM models are in service, and different jobs may use different ones. Each job $j$ is created at timestamp $c_j$, is scheduled at $s_j$, and finishes at $f_j$.

Over an operating window $[t_0, t_1]$ the problem has two objectives: job completion throughput $H_{[t_0,t_1]}$, the jobs finishing inside the window; cluster energy $E_{[t_0,t_1]}$, summed over the set $\mathcal{M}$ of all master and worker nodes in the K8s cluster.
\begin{equation}
H_{[t_0,t_1]} = \frac{\left|\{\, j : t_0 \le f_j \le t_1 \,\}\right|}{t_1 - t_0}
\label{eq:throughput}
\end{equation}
\begin{equation}
E_{[t_0,t_1]} = \sum_{m \in \mathcal{M}} \int_{t_0}^{t_1} P_m(t)\, dt
\label{eq:energy}
\end{equation}
where $P_m(t)$ is the total instantaneous power of node $m$.

A job can be scheduled only when its declared request fits the free capacity of a node:
\begin{equation}
s_j \in \left\{\, t \ge c_j \mid \exists m \in \mathcal{M}: \mathbf{r}_j \preceq \mathbf{F}_m(t) \,\right\}
\label{eq:placeable}
\end{equation}
where $\mathbf{r}_j$ is the request vector of job $j$ and $\preceq$ means that every entry of $\mathbf{r}_j$ is no larger than the matching entry of $\mathbf{F}_m(t)$. Free capacity $\mathbf{F}_m(t)$ is the allocatable capacity of node $m$ minus the requests committed by all pods already running on it at time $t$. The problem is to selectively modify the request vector of each job $j$ over its lifetime $[c_j, f_j]$, subject to the schedulability constraint above, to maximize $H_{[t_0,t_1]}$ and minimize $E_{[t_0, t_1]}$. 

%% file: 3_method.tex
\section{Design}
\label{sec:design}

To address over-provisioning-induced pending, three capabilities are needed. First, a quick screening at pod or job creation judges at a high level whether the declared compute resource requests roughly match the workload revealed by the pod or job definition. Second, a detailed prediction infers resource needs from workload behaviors extracted from the source code, including the software libraries imported, the tools integrated, the task execution parameters specified, the environmental variables defined, and the LLM prompts provided. Third, a calibration periodically monitors the actual resource consumption of all running workloads and refines the provisioned resource amount to match the observed usage.

The three capabilities are grouped separately by frequency, latency, and tools: screening runs per job creation with low-latency quick utilities on the admission path, quickly judging whether the job is likely over-provisioned from the workload definition; prediction runs only when screening flags over-provisioning, takes longer, and uses an LLM with recursive container overlay and software stack inspection to probe the source code from each container's entry command; calibration runs periodically in the background, performs cluster monitoring database queries to check the resource consumption amount and pattern of all workloads, and flags observed over-provisioning across the cluster. The three capabilities therefore become one agent each: the Interface Agent, the Planner Agent, and the Monitoring Agent.

\begin{figure}[!ht]
  \centering
  \includegraphics[width=0.95\linewidth]{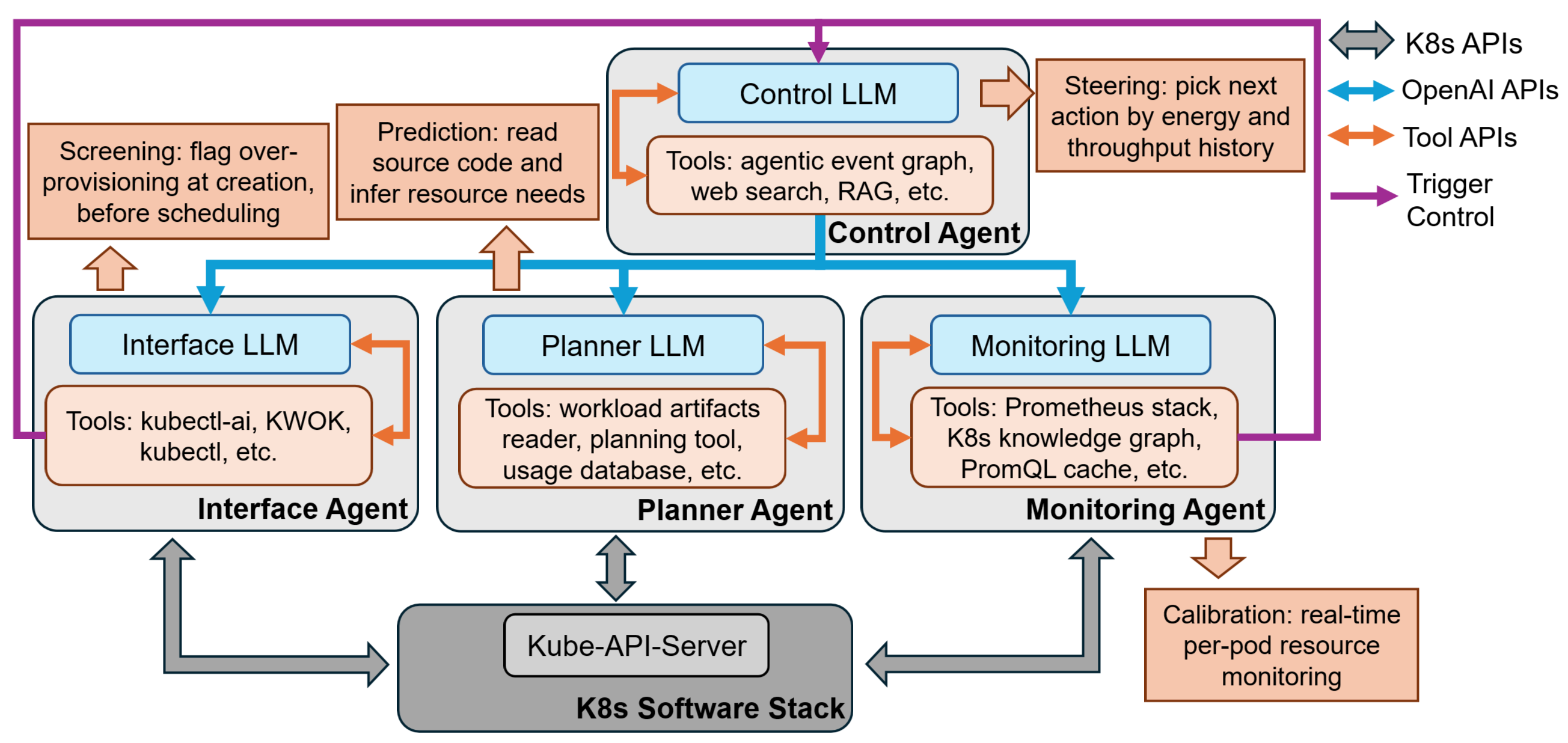}
  \caption{The four-agent design. The Control Agent coordinates three specialists, each pairing a dedicated LLM with a tool set: the Interface Agent checks every arriving workload at creation, the Planner Agent reads workload source code and predicts resource needs, and the Monitoring Agent tracks running workloads' resource consumption \doweaccept{for calibrating} provisioned resources. The Interface Agent \doweaccept{triggers the Control Agent on a new workload arrival}, and the Monitoring Agent on a detected over-provisioning. On each trigger, the Control Agent decides which specialists to invoke and instructs their tool calls.}
  \label{fig:overview}
\end{figure}

The three specialists each solve a different part of the problem, and steering control is required to join the parts. Non-over-provisioned workloads only go through screening; some others need screening and prediction to resolve over-provisioning; a new workload with unfamiliar resource usage patterns needs the full round including screening, prediction, monitoring, and feedback into prediction that lets the system remember its characteristics. The Control Agent provides this steering: it holds the context of all three, prompts each at the right moment, shares what each learned and how much more evidence to collect, \doweaccept{and iterates until an over-provisioning event is resolved.} The four-agent architecture of \papername is shown in Figure~\ref{fig:overview}.

\subsection{The Four Agents}
\label{sec:design-agents}

The Interface Agent is \papername's workload entry point and the only agent on the workload admission path. It intercepts each workload creation, reads the workload definition, judges at a high level whether the declared requests match the workload, and reports to the Control Agent. Its LLM is backed by kubectl-ai~\cite{kubectiai}, the KWOK simulator~\cite{kwok}, and kubectl: kubectl-ai extracts and interprets the workload manifest and screens the workload characteristics, the KWOK simulator mirrors the cluster state and verifies the workload definition in syntax and functionality for correct and safe workload creation, and kubectl performs the actual creation. A dedicated K8s service account and cluster role confine the Interface Agent to the namespace hosting user workloads, leaving cluster management components in other namespaces untouched.

The Planner Agent produces the resource predictions, invoked by the Control Agent. Its LLM is paired with a pod source-code reader that extracts the pod YAML, ConfigMap, and docker image overlay file system through step-wise partial extraction, recursively tracing the workload source code from the container entry command through the whole software stack. A resource planning tool then helps the LLM propose the adjusted requests and limits, and it patches the pending pods the Control Agent points to. A workload usage database serves as the retrieval-augmented generation (RAG) context during LLM inference, with periodic updates from the Monitoring Agent keeping the database comprehensive, accurate, and up-to-date.

The Monitoring Agent runs periodically in the background and checks the actual resource consumption of all running workloads. Its LLM generates and issues PromQL queries to the Prometheus stack that monitors the cluster, guided by a knowledge graph of K8s concepts and relationships, the current cluster state (pods, nodes, GPUs), and the mapping of metrics to K8s resources. The knowledge graph is adapted from PromCopilot~\cite{promcopilot}. A PromQL cache reuses the query code on frequent queries, and when the Control Agent requests a new query, the Monitoring Agent drafts it and adds it to the cache. When it observes a workload whose consumption sits far below its request, it measures the size of the gap and the monitored duration, then reports to the Control Agent.

The Control Agent provides the global steering the three specialists need. On each trigger it decides which specialists to invoke and instructs which tools each should use. It carries the shared context through which the three specialists exchange information. Its LLM is paired with RAG over infrastructure, software, and hardware knowledge and the multi-agent conversation history, a webpage search tool for application-specific behavior from websites such as StackOverflow and GitHub, and an agentic event graph search tool for overall steering control. This steering decides when the cluster as a whole needs action, covering workload consolidation and node power-state control: consolidation reassigns a workload through an alternative bin-packing K8s scheduler, and power-state control runs a daemon on each node that puts the node to sleep (S3), suspend (S4), or shutdown (S5), and wakes it to idle (S0) when needed. \S\ref{sec:design-graph} formalizes this steering as a learning-based search over the agentic event graph.

\subsection{Steering with the Agentic Event Graph}
\label{sec:design-graph}

\begin{figure}[!ht]
  \centering
  \includegraphics[width=0.95\linewidth]{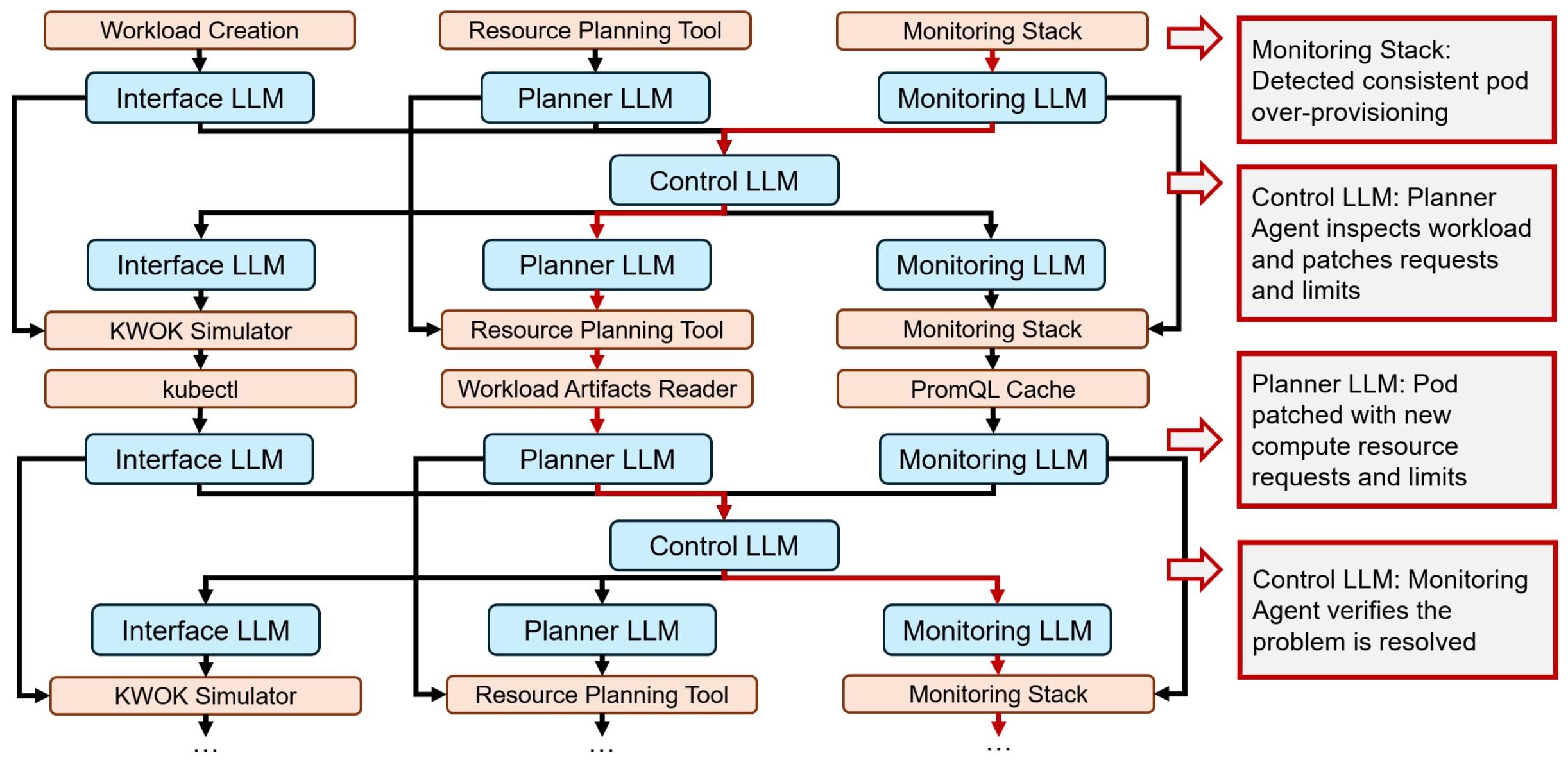}
  \caption{\doweaccept{Agentic event graph} search for one over-provisioning event. Time flows downward through \doweaccept{events forming the graph's vertices,} steered by the Control Agent. \doweaccept{The right panel traces the episode from detecting over-provisioning to verifying its resolution. Black arrows mark available actions, red arrows mark those taken.}}
  \label{fig:graphsearch}
\end{figure}

The Control Agent steers with the agentic event graph, a record of what the cluster did and what happened next. Each time a specialist report triggers the Control Agent, the graph gains a vertex holding that report and the cluster state at the moment, and an edge for the action taken there, labeled afterward with the energy and throughput change the next vertex observes. Multiple actions are available at every vertex: the Interface Agent can patch a deployment/job; the Planner Agent can patch a pod's requests and limits; the Monitoring Agent can observe longer or verify a resolution; and the Control Agent can steer the specialists towards lower K8s cluster energy and higher throughput. Figure~\ref{fig:graphsearch} traces one episode from a flagged potential over-provisioning to a verified resolution, and Appendix~\ref{app:steering} gives the detailed formalization.

%% file: 4_implementation.tex
\section{Implementation}
\label{sec:impl}

\papername realizes the four agents of \S\ref{sec:design-agents} as four K8s deployments, one pod per agent, in a dedicated namespace. The Interface Agent pod runs its LLM session with kubectl and kubectl-ai~\cite{kubectiai} in one container and the KWOK simulator~\cite{kwok} in another; the Planner and Control Agent pods hold a single container each; the Monitoring Agent pod holds three containers for its LLM session, knowledge graph, and database. Each agent's direct access to the K8s cluster is carefully role-scoped to what its task requires: the Interface Agent reads cluster-wide and writes only to the user-workload namespace for workload creations; the Planner Agent reads the user-workload namespace and patches only the resource provisioning requests and limits of its pods there; the Monitoring Agent only queries the Prometheus K8s cluster monitoring stack under a strict network policy; the Control Agent talks only to the other three agents and to the power-state daemon on the worker nodes, with no direct access to the K8s control plane.

\begin{figure}[!ht]
  \centering
  \includegraphics[width=0.95\linewidth]{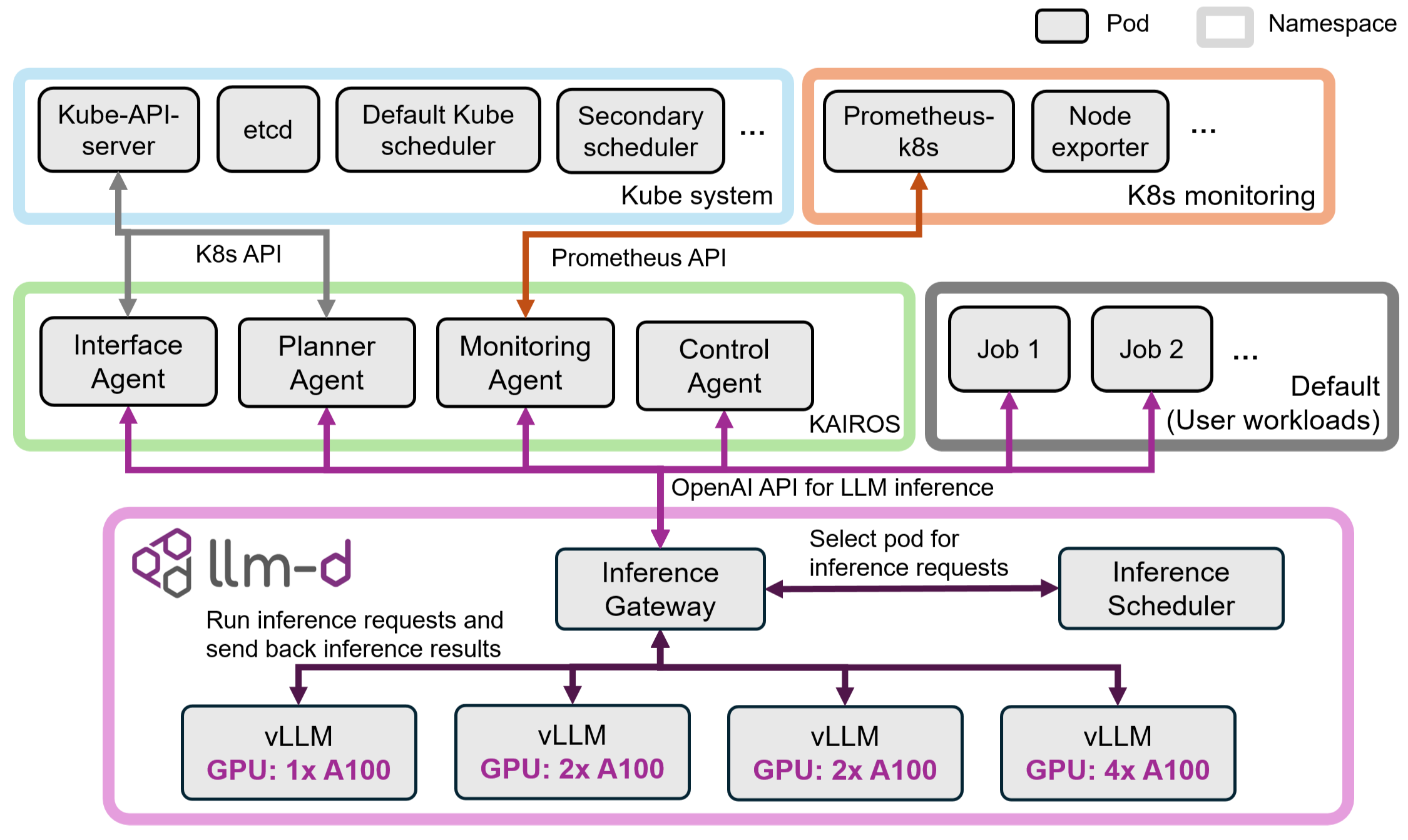}
  \caption{The K8s pod view of \papername implementation. The four agent pods run in a dedicated namespace beside the system pods and monitoring stack; user jobs run in the default namespace, with LLM inferences served by llm-d, whose gateway dispatches requests to vLLM replicas. \papername talks to other components of the K8s cluster through the K8s and Prometheus APIs and runs agent LLM inference from the same llm-d backend as user workloads.}
  \label{fig:hierarchy}
\end{figure}

All four agents reach the llm-d inference gateway in the K8s cluster for LLM inference requests. None of the four agent pods owns a GPU. Instead, they run their LLM inference requests on the same backend that serves the user pods through the llm-d inference gateway. Their requests batch together with the user traffic, adding only intermittent, event-driven load to the llm-d backend that is already running, instead of using dedicated GPUs that would sit idle between agent event bursts, wasting energy and capping maximum LLM inference throughput on user workloads achievable through using all GPUs. The result is an AI-native framework whose intelligence, control, and deployment all live inside the K8s llm-d cluster it manages, as shown in Figure~\ref{fig:hierarchy}.

\papername is packaged as a cloud-native K8s plugin. Its four agents run as single-replica Deployments in a dedicated namespace; one script installs and uninstalls the plugin with no llm-d modifications, no new custom resource definitions, and no disruption to running workloads. It self-heals as the deployment controller auto-restarts a pod in case of any unexpected crash, and degrades gracefully on LLM inference failures or timeouts (Appendix~\ref{app:degrade}). \papername ships in two flavors: energy saving and maximum user-workload throughput. In the energy-saving flavor, a bin-packing K8s scheduler consolidates load onto a subset of nodes, freeing the Control Agent to change the power state of the rest (sleep or shutdown) after they stay idle beyond a pre-configured duration; in the throughput flavor, the default Kube Scheduler keeps nodes evenly loaded and the Control Agent steers without making power-state decisions. Together, these make optimization for energy or throughput a one-click choice on existing llm-d clusters. \doweaccept{\papername's implementation follows the same scaling practice as llm-d and the Kube Scheduler, and nothing in its design prevents it from scaling to clusters of hundreds or thousands of nodes.}

%% file: 5_evaluation.tex
\section{Evaluation}
\label{sec:eval}

We deploy \papername on a multi-node, multi-GPU llm-d K8s cluster and run it under low, medium, and high load against default llm-d and the Kubernetes Vertical Pod Autoscaler (VPA), the SOTA monitoring-based right-sizing solution \cite{vpa}. Against the better baseline on each metric, \papername improves both cluster energy and job completions at every tier: 24.3\% and 16\% at low load, 18.9\% and 37\% at medium, and \doweaccept{9.5\%} and $2.19$x at high load, where disabling node power-state control reaches $2.58$x completions at 24.5\% higher energy. The subsections take the three tiers in turn, and \S\ref{sec:eval-ablation} isolates each agent's contribution by disabling the four agents one at a time. The limitations of cluster size and workload assumptions are discussed in Appendix~\ref{sec:future}.
\input{5_1_experimental_setup}
\input{5_2_results_low_medium}
\input{5_3_results_high}
\input{5_4_results_ablation}

%% file: 5_1_experimental_setup.tex
\subsection{Experimental Setup}
\label{sec:eval-setup}

The testbed is a three-node bare-metal GPU cluster in a research datacenter: one master and two workers, with hardware listed in Table~\ref{tab:cluster}. Every node runs Ubuntu 24.04 with K8s 1.34 and llm-d 0.7 under root access, which enables accurate power monitoring and power-state control, and the master is schedulable for user workloads. Three Qwen LLMs are served through llm-d, each with its own replica group horizontally autoscaled by llm-d 0.7's default load-aware HPA: each Qwen 3.5 4B and 9B replica occupies a single A100 with 64k and 128k context respectively; each Qwen 3.6 27B replica runs tensor-parallel across two A100s with 128k context. The four \papername agents run their own LLM inference on Qwen 3.5 9B through the same llm-d serving stack as the user workloads.

\begin{table}[t]
  \centering
  \scriptsize
  \setlength{\tabcolsep}{3pt}
  \begin{tabularx}{\linewidth}{@{}>{\hsize=0.63\hsize}Y >{\hsize=1.45\hsize}Y >{\hsize=1.25\hsize}Y >{\hsize=0.55\hsize}Y >{\hsize=1.0\hsize}Y@{}}%
    \toprule
    \textbf{Node} & \textbf{Server model} & \textbf{CPU} & \textbf{DRAM} & \textbf{GPUs} \\
    \midrule
    Master    & Supermicro 4028GR-TRT2 & 2x Xeon E5-2697 v4 (36c/72t) & 1\,TB DDR4 & 2x A100 40\,GB PCIe \\[2pt]
    Worker 1  & Supermicro SYS-420GP-TNAR+ & 2x Xeon Gold 6342 (48c/96t) & 2\,TB DDR4 & 8x A100 80\,GB SXM4 \\[2pt]
    Worker 2  & Supermicro SYS-420GP-TNAR+ & 2x Xeon Gold 6342 (48c/96t) & 2\,TB DDR4 & 8x A100 80\,GB SXM4 \\
    \bottomrule
  \end{tabularx}
  \caption{Cluster hardware specifications. The thermal design power is 250\,W per A100 PCIe GPU and 400\,W per A100 SXM4 GPU.}
  \label{tab:cluster}
\end{table}

The workloads comprise six agentic job types across the coding, math, and science families (Table~\ref{tab:workloads}). Each job type pairs one of the three served Qwen LLMs with a harness of a distinct resource profile, covering CPU- and GPU-intensive, steady and bursty demand, and 4B to 27B models. Within each job type, jobs carry different configurations, so no job repeats one seen before. Jobs arrive as a Poisson process over a fixed 3.5-hour window that begins with the whole cluster up and idle, and we report energy and job completion throughput over the steady-state 3-hour tail. For a comprehensive evaluation, we drive load through the Poisson arrival rate of jobs at three levels spanning the full operating range of a production cluster: low, with a mean inter-arrival time of 6\,min per job, where idle energy dominates; medium, with a mean inter-arrival time of 4\,min per job, where the cluster is busy with scheduling headroom; and high, with a mean inter-arrival time of 2\,min per job, where over-provisioned requests saturate capacity and long pending queues build.

\begin{table}[t]
  \centering
  \fontsize{7.5}{9}\selectfont
  \setlength{\tabcolsep}{6pt}
  \begin{tabularx}{\linewidth}{@{}>{\raggedright\arraybackslash}X l c l l@{}}%
    \toprule
    \textbf{Job} & \textbf{Type} & \textbf{LLM} & \textbf{CPU/DRAM} & \textbf{GPU} \\
    \midrule
    OpenEvolve (Circle)   & Coding  & 9B  & medium           & high/med \\
    OpenEvolve (TSP)      & Coding  & 4B  & low              & medium \\
    FunctionEvolve        & Math    & 9B  & prolonged high   & med/low \\
    LLM-SR                & Math    & 4B  & low              & low  \\
    \doweaccept{FoamAgent Adv.}   & Science & 27B & few high peaks   & high \\
    \doweaccept{FoamAgent Basic}  & Science & 27B & many short peaks & med  \\
    \bottomrule
  \end{tabularx}
  \caption{Agentic workloads: OpenEvolve (AI for Coding) optimizes Python code for circle packing and the traveling salesman problem; FunctionEvolve and LLM-SR (AI for Math) rediscover novel equations on LLM-SRBench; \doweaccept{FoamAgent} (AI for Science) runs Foam-Agent simulations on CFDLLMBench. The CPU/DRAM column sketches each harness's usage profile, and the GPU column shows each job's LLM inference profile.}
  \label{tab:workloads}
\end{table}

The evaluation compares three configurations under identical testbed, job types, and cluster loads, varying only the vertical autoscaling of harness pods: \textbf{Default llm-d}, stock llm-d with load-aware HPA and no calibration of harness-pod resource requests and limits, reproducing the over-provisioned status quo out of the box; \textbf{VPA}, stock llm-d with HPA plus the standard K8s VPA, rescaling CPU and DRAM requests from live metrics-server usage; \textbf{\papername}, our full four-agent plugin described in \S\ref{sec:design} and \S\ref{sec:impl}. For statistical significance, each configuration runs three times at each load level, 3.5\,h per run (last 3\,h reported). Every run is also screened for the under-provisioning risk: across all runs of \papername (including ablations in \S\ref{sec:eval-ablation}), no out-of-memory (OOM) kill and no unexpected pod or job restart occurs, showing no sign of under-provisioning risk during our experiments.

VPA~\cite{vpa} is the most widely used monitoring-based vertical autoscaler in K8s and the strongest fairly comparable one on our stack, run with its default parameters. The remaining autoscaling solutions either do not apply or would not admit a fair comparison: Autopilot~\cite{autopilot} and Resource Central~\cite{resourcecentral} bind their recommendations to their own providers' managed node pools; FIRM~\cite{firm} presumes the fleet-scale resource usage history behind its model and an additional model training stage. VPA is therefore the right reference point for \papername.

For the highest power-measurement accuracy across all bare-metal nodes, we use two means: Kepler~\cite{kepler} for in-K8s, high-resolution node- and pod-level reports; BMC over IPMI for out-of-K8s node-level reports while a node executes a power-state change such as waking from suspend or shutting down. To keep our experiments realistic, every node undergoing a power-state change actually leaves the K8s cluster, and we record the real latencies this induces, from draining K8s workloads and kube-system operators to the additional pod startup latency during node booting or K8s cluster re-joining. More details are provided in Appendix~\ref{app:powercycle}.

%% file: 5_2_results_low_medium.tex
\subsection{Experimental Results: Low and Medium Load}
\label{sec:eval-low-medium}

\begin{figure}[t]
  \centering
  \includegraphics[width=\linewidth]{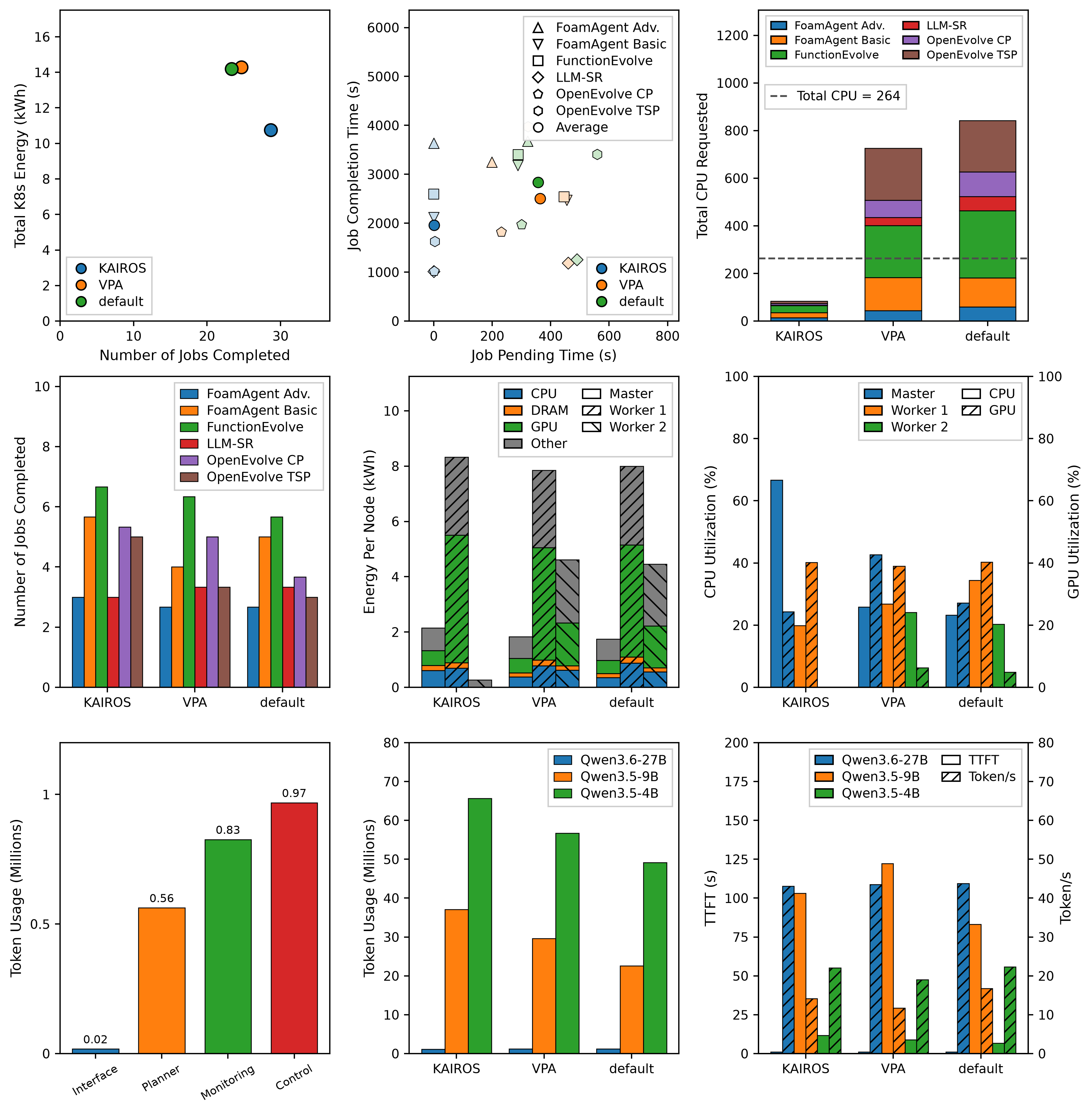}
  \caption{Low load: cluster energy, completion/pending time, requested CPU, per-node energy, utilization, and token/throughput metrics for \papername, VPA, and default llm-d.}
  \label{fig:low-timeseries}
\end{figure}

\begin{figure}[t]
  \centering
  \includegraphics[width=\linewidth]{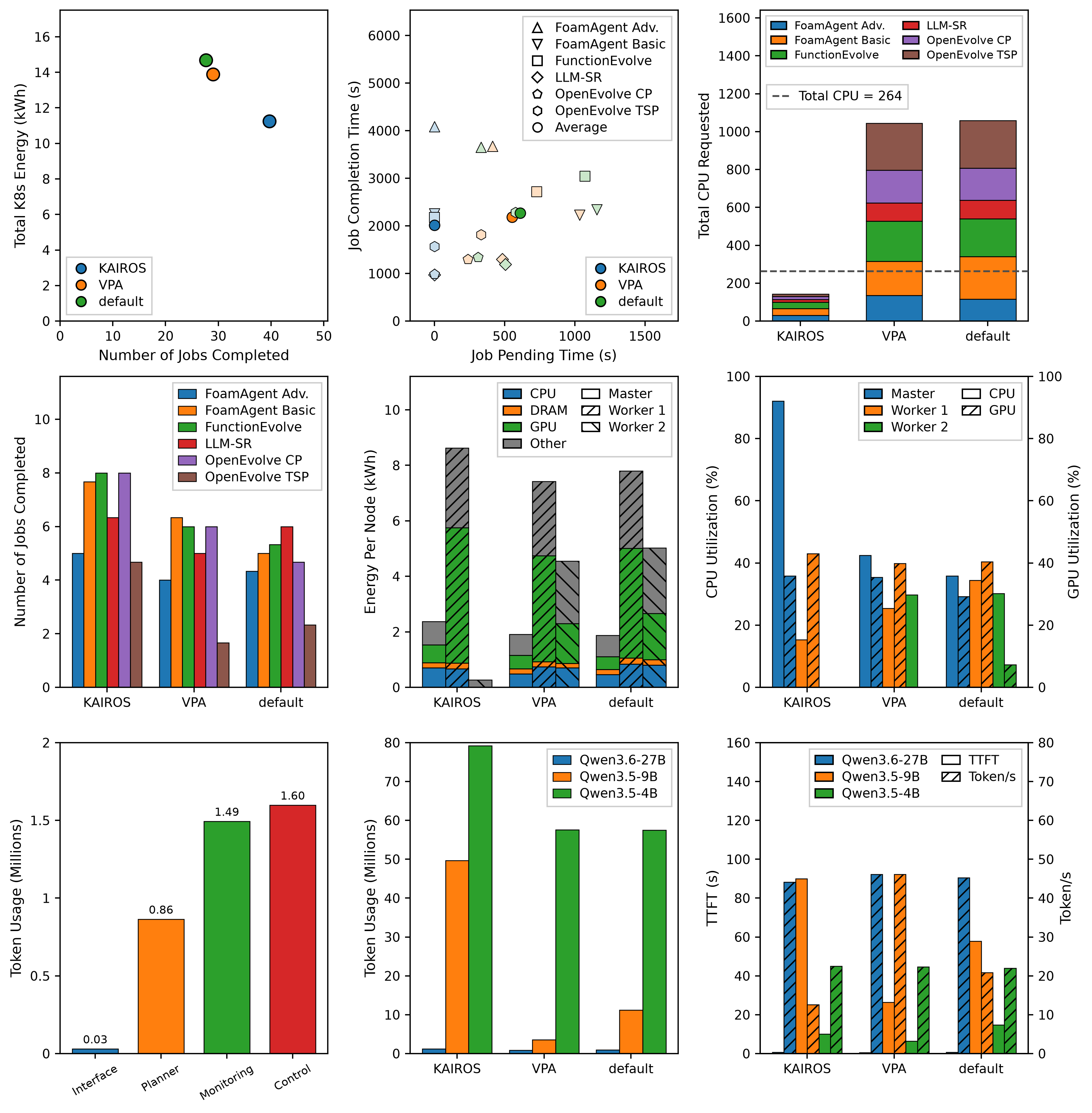}
  \caption{Medium load: cluster energy, completion/pending time, requested CPU, per-node energy, utilization, and token/throughput metrics for \papername, VPA, and default llm-d.}
  \label{fig:medium-timeseries}
\end{figure}

At low and medium load, \papername uses less energy and completes more jobs than both baselines, as quantified in Tables~\ref{tab:low} and~\ref{tab:medium}. More accurate right-sizing at admission enables better resource consolidation in scheduling and placement, so that worker nodes which would otherwise sit mostly idle can leave the K8s cluster and save power. Figures~\ref{fig:low-timeseries} and~\ref{fig:medium-timeseries} show this from three sides. First, the pending time of \papername averages near zero (upper middle plots): the four agents resize pods within the admission frame, so most pods reach the scheduler already right-sized and are placed without waiting long in the pending queue. Second, the requested-CPU and CPU-usage panels (upper right and middle right, averaged over the 3-hour run, including the calibrated values under \papername and VPA) show that the gap between total CPU requested and actual usage is far smaller in \papername than under VPA and default llm-d, whose requests claim several times the cluster capacity: \papername predicts and calibrates resource needs far more accurately than the baselines. Third, the per-node energy panels account for the saving: the master and Worker 1 draw comparable energy across all configurations; Worker 2 under the baselines runs nearly idle in the cluster, and \papername's Worker 2 consumes the least, having left the cluster for most of the run. GPUs take a large share of the energy consumption on both workers while CPU usage stays moderate: at these load levels the cluster is not yet saturated on actual CPU usage, only saturated in declared requests under VPA and default llm-d.

\papername's own overhead is minor: the four agents consume \doweaccept{under 8\%} of the tokens served on their Qwen 3.5 9B backend, with little impact on the llm-d serving of user workloads, and the Interface Agent, with LLM reasoning disabled for faster decisions, spends far fewer tokens than the other three. Token consumption across all configurations follows the workload structures of \S\ref{sec:mot-workloads}: Qwen 3.5 4B consumes the most, because coding optimization asks the LLM to generate as many new code candidates as possible; Qwen 3.6 27B consumes the least, because AI for Science spends most of its time in tool-calling simulations and runs LLM inference only to generate a new simulation setup or fix an existing one.

\begin{table}[t]
  \centering
  \footnotesize
  \setlength{\tabcolsep}{4pt}
  \begin{tabular}{@{}lccc@{}}
    \toprule
    \textbf{Low load (3h)} & \textbf{\papername} & \textbf{VPA} & \textbf{Default} \\
    \midrule
    Energy (kWh)                    & \textbf{10.75} & 14.29 & 14.20 \\
    Job completions                 & \textbf{28.67} & 24.67 & 23.33 \\
    \bottomrule
  \end{tabular}
  \caption{Low-load results. \papername saves 24.3\% energy against the
  better baseline while completing 16\% more jobs.}
  \label{tab:low}
\end{table}

\begin{table}[t]
  \centering
  \footnotesize
  \setlength{\tabcolsep}{4pt}
  \begin{tabular}{@{}lccc@{}}
    \toprule
    \textbf{Medium load (3h)} & \textbf{\papername} & \textbf{VPA} & \textbf{Default} \\
    \midrule
    Energy (kWh)                    & \textbf{11.26} & 13.89 & 14.70 \\
    Job completions                 & \textbf{39.67} & 29.00 & 27.67 \\
    \bottomrule
  \end{tabular}
  \caption{Medium-load results. \papername saves 18.9\% energy against the
  better baseline while completing 1.37x more jobs.}
  \label{tab:medium}
\end{table}

%% file: 5_3_results_high.tex
\subsection{Experimental Results: High Load}
\label{sec:eval-high}

\begin{figure}[t]
  \centering
  \includegraphics[width=\linewidth]{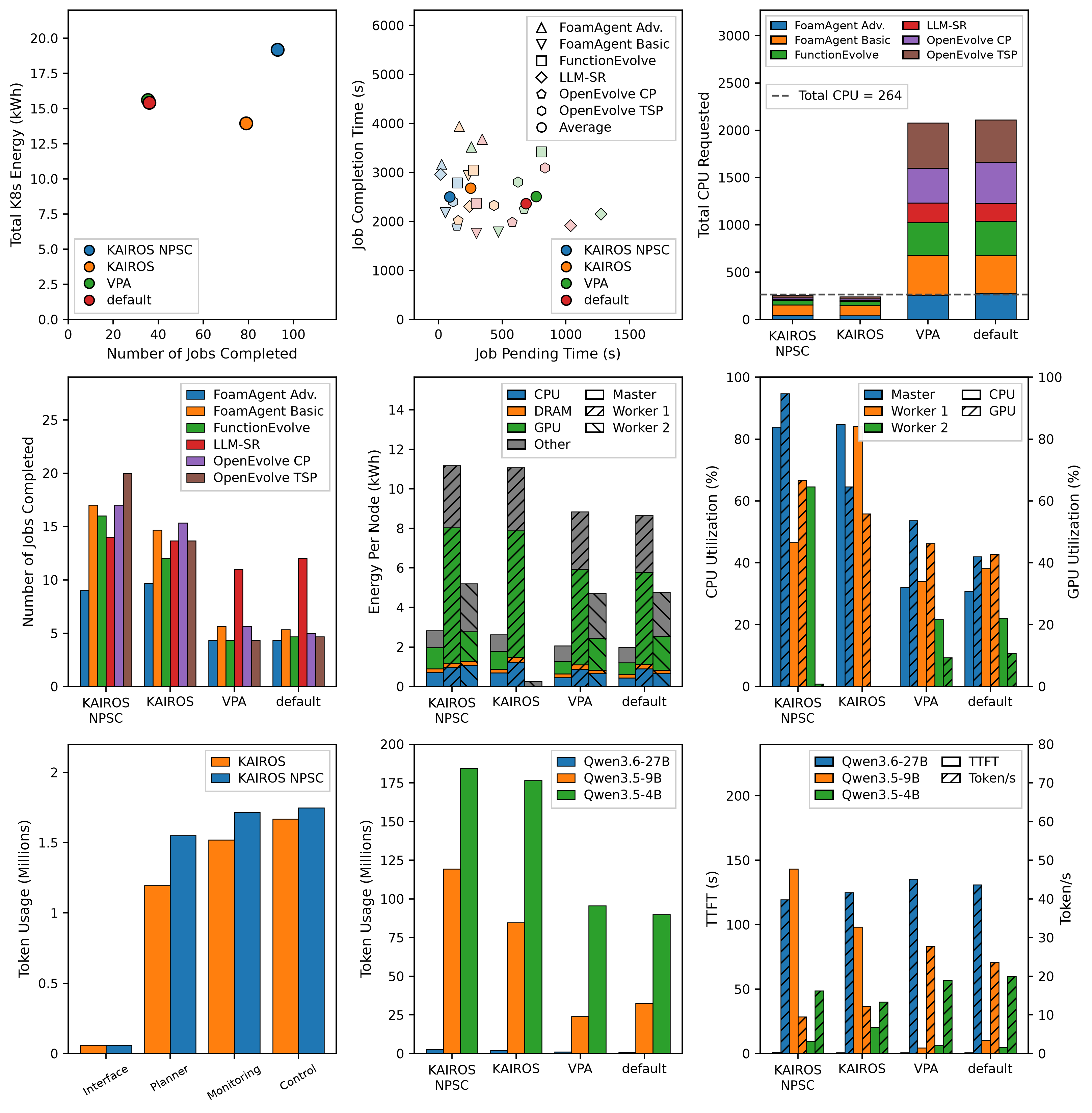}
  \caption{High load: cluster energy, completion/pending time, requested CPU, per-node energy, utilization, and token/throughput metrics for \papername NPSC, \papername, VPA, and default llm-d.}
  \label{fig:power-ablation-timeseries}
\end{figure}

At high load, the much heavier job volume stretches job pending times significantly and delays job completion for all four configurations: \papername, \papername with no power-state control (NPSC), VPA, and default llm-d. Figure~\ref{fig:power-ablation-timeseries} repeats the panels of \S\ref{sec:eval-low-medium}, and in the requested-CPU and CPU-usage panels (upper right and middle right) \papername and \papername NPSC estimate far more accurately than the two baselines: declared requests under VPA and default llm-d reach about 8x the cluster's total CPU capacity while average CPU usage stays below 50\% across the master and both workers. The two \papername runs instead resolve over-provisioning at workload arrival, and the effect is visible as very high CPU usage on the worker nodes: pods are right-sized at creation with the best prediction of their true demand and start running as soon as the cluster has sufficient computing resources, instead of staying stuck in the pending queue and delaying completion.

The power-state control setting decides the energy-versus-throughput trade-off between the two settings of our four-agent solution: \papername consolidates workloads and lets idle workers leave the cluster to save energy, while \papername NPSC keeps more workers in service for higher throughput. \papername still packs all workloads onto the master and Worker 1, which saves energy against VPA and default llm-d in Table~\ref{tab:power-ablation} while driving CPU usage on both worker nodes very high. \papername NPSC never lets Worker 2 leave the cluster, pushes its CPU far higher, and completes significantly more jobs than all the other configurations while using more energy than all of them. LLM token usage is proportional to the number of jobs completed. The per-workload panels show the effect of the baselines' inflated requests: \doweaccept{LLM-SR jobs dominate the completions of VPA and default llm-d far more than they do under \papername, because LLM-SR jobs are the smallest overall and the majority of the work that their over-provisioning leaves room for, while other jobs are blocked from being scheduled by over-provisioning-induced pending.}

\begin{table}[t]
  \centering
  \footnotesize
  \setlength{\tabcolsep}{2pt}
  \begin{tabular}{@{}lcccc@{}}
    \toprule
    \textbf{High load (3h)} & \textbf{\papername} & \textbf{NPSC} & \textbf{VPA} & \textbf{Default} \\
    \midrule
    Energy (kWh)                & \textbf{13.96} & 19.20 & 15.61 & 15.42 \\
    Job completions             & 79.00 & \textbf{93.00} & 35.33 & 36.00 \\
    \bottomrule
  \end{tabular}
  \caption{High-load results: \papername with node power-state control,
  \papername NPSC, and the baselines.
  \papername completes 2.19x the better baseline while saving \doweaccept{9.5\%}
  energy; \papername NPSC achieves 2.58x completions at 24.5\% higher energy.}
  \label{tab:power-ablation}
\end{table}

%% file: 5_4_results_ablation.tex
\subsection{Ablation Study}
\label{sec:eval-ablation}

\begin{figure}[t]
  \centering
  \includegraphics[width=\linewidth]{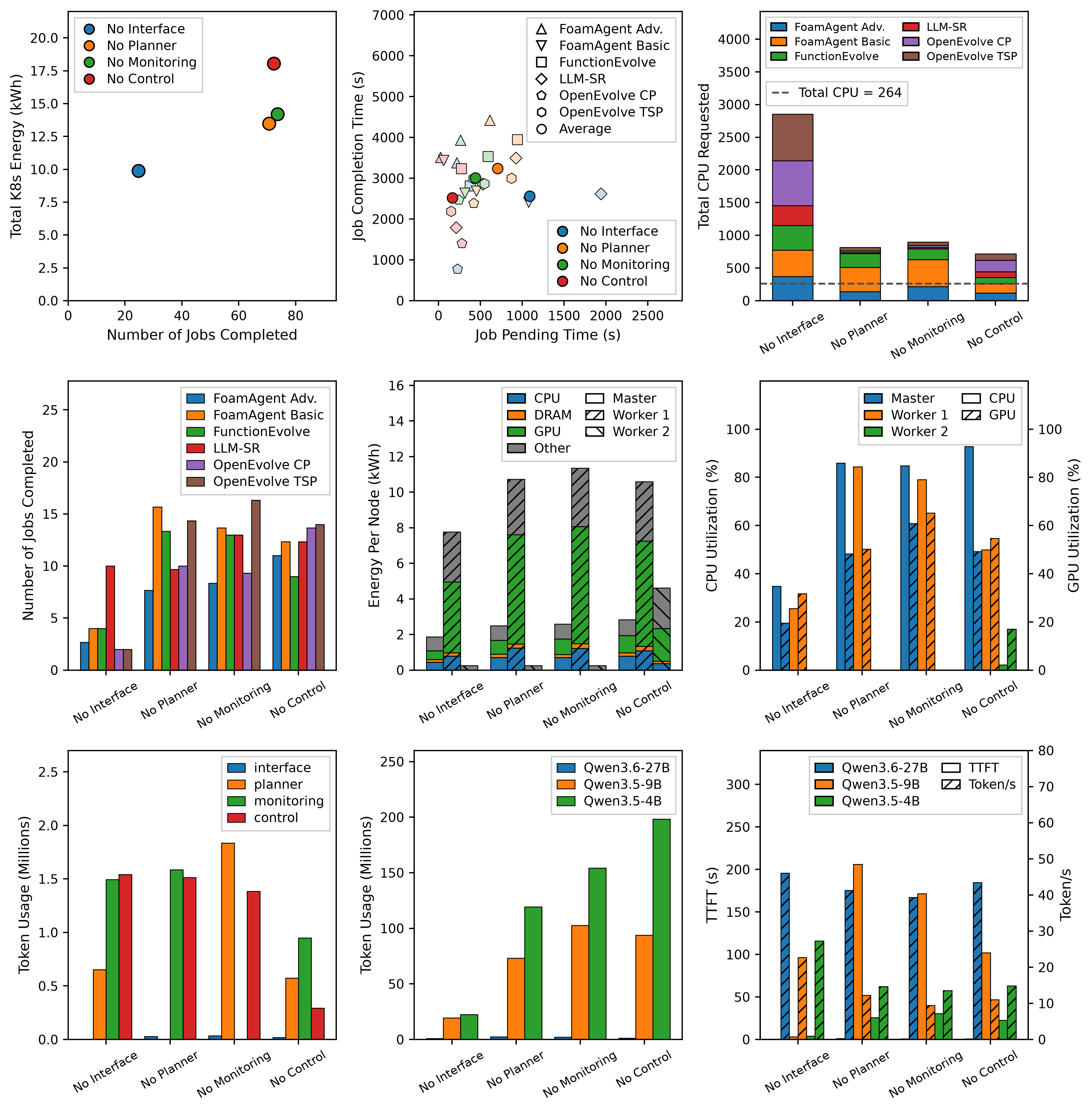}
  \caption{Agent ablation: energy, completion/pending time, requested CPU, per-node energy, utilization, and token/throughput metrics per disabled-agent configuration.}
  \label{fig:ablation-timeseries}
\end{figure}

To quantitatively measure what each agent contributes, we disable one agent at a time under high load, by switching off that agent's defining core function and leaving the other three unchanged: K8s pod/job screening at workload creation for the Interface Agent; source code and pod/job YAML manifest scanning for the Planner Agent; generating and issuing fine-grained, customized PromQL queries to the Prometheus K8s cluster monitoring database for the Monitoring Agent; historical memory and graph search steering for the Control Agent. Every removal lowers throughput or raises energy (Table~\ref{tab:ablation}, Figure~\ref{fig:ablation-timeseries}), confirming that all four agents are needed. Interface-off loses the most, finishing under a third as many jobs as the all-four-agent \papername: in the requested-CPU panels (upper right) its aggregate requests climb back to the heavily over-provisioned level, around 10x the cluster's total CPU capacity. Its energy is the lowest in the study, and that is starvation rather than efficiency: pending queues grow long, most jobs never finish inside the 3-hour window, and many never start running.

The Interface Agent is the primary way of performing admission-frame right-sizing, addressing over-provisioning before scheduling, and without it \papername falls back to a VPA-like solution with optional source code reading. With no screening at workload entry, no pending pod is resized until it is scheduled, placed, and running; the Control Agent still prefers to make one worker node leave the K8s cluster to save energy, which lengthens pending time and lowers job completion throughput further. Consistent with \S\ref{sec:mot-vpa}, these results show that over-provisioning must be addressed at workload creation, not after the workload runs, where VPA and the other monitoring-based vertical autoscalers act. In the token panels (lower left) Control-off still consumes tokens, because the Control Agent keeps sharing and commenting on the shared context of the other three specialists, while disabling graph steering removes the majority of its token use. Planner-off and Monitoring-off keep throughput at around 90\% of the all-four-agent \papername, because source code reading and fine-grained live usage monitoring characterize the same workload resource needs from two directions, and either one alone recovers much of what the other contributes. Control-off, in contrast, draws the highest energy in the study by keeping Worker 2 in the cluster nearly idle throughout. \papername works best when the four agents collaborate seamlessly toward the same goal, resolving over-provisioning from workload creation to workload finish through entry-time screening, source code inspection, real-time monitoring, and agentic steering as graph search.

\begin{table}[t]
  \centering
  \footnotesize
  \setlength{\tabcolsep}{3pt}
  \begin{tabular}{@{}lcccc@{}}
    \toprule
    \textbf{High load (3h)} & \textbf{Interface} & \textbf{Planner} & \textbf{Monitoring} & \textbf{Control} \\
    \midrule
    Energy (kWh)        & 9.89 & 13.49 & 14.21 & 18.05 \\
    Job completions     & 24.67 & 70.67 & 73.67 & 72.33 \\
    \bottomrule
  \end{tabular}
  \caption{Agent ablation under high load, one agent disabled per column (full \papername: 13.96\,kWh, 79.00 jobs).}
  \label{tab:ablation}
\end{table}

%% file: 6_relatedwork.tex
\section{Related Work}
\label{sec:related}

Systems provisioning treats the declared request vector as ground truth. HPA~\cite{hpa} scales replicas on load, the cluster autoscaler~\cite{clusterautoscaler} and Karpenter~\cite{karpenter} place nodes against committed requests, llm-d~\cite{llmd} and AIBrix~\cite{aibrix} autoscale serving replicas, Autopilot~\cite{autopilot} and Resource Central~\cite{resourcecentral} recommend sizes from fleet history, and VPA~\cite{vpa} and FIRM~\cite{firm} recalibrate from live usage once pods run, all blind to pending pods without history (\S\ref{sec:mot-vpa}). \papername acts at admission, supplying more accurate prediction and calibration that make better workload consolidation possible.

Existing work on LLM-aided cluster automation covers pieces of \papername's functionality in isolation, but none closes the loop inside production provisioning. kubectl-ai~\cite{kubectiai} and LLM manifest synthesis~\cite{kubeyaml} \doweaccept{translate natural language or Compose specifications into} K8s declarations rather than correcting them; LASER~\cite{laser} regresses resource and runtime from serialized job configurations, never from a pod's own source code; PromCopilot~\cite{promcopilot} and MonitorAssistant~\cite{monitorassistant} answer metric questions without feeding the result back into resource requests; STRATUS~\cite{stratus}, KubeIntellect~\cite{kubeintellect}, and learned cloud schedulers~\cite{micasched} orchestrate agents or heuristics but never steer pod requests by observed energy and job-completion throughput.

%% file: 7_conclusion.tex
\section{Conclusion}
\label{sec:conclusion}

Over-provisioned agentic AI harness pods waste cluster energy, and under load they strand in pending in ways monitoring-based vertical autoscalers can never fix: right-sizing must act at pod entry, before scheduling. \papername corrects each pod's requests from its source code and manifest, refines them with live monitoring, and steers the cluster with an energy- and throughput-aware graph search. On a real GPU cluster it saves up to 24.3\% of cluster energy at low load and lifts job completion throughput by up to 2.58x at high load. \papername will be open sourced to benefit the research community.

%% file: appendix/appendix_steering.tex
\appendices
\section{Formalization of the Agentic Event Graph Steering}
\label{app:steering}

The Control Agent steers the four-agent framework through a search over the agentic event graph $G$. A vertex is a single trigger event, either a specialist LLM call or a tool trigger, recorded together with a snapshot of the cluster state. An edge is an action taken at that vertex; once the next vertex is observed, the edge carries the energy and throughput change that action produced. The Control Agent keeps a graph collection that grows episode by episode: it holds the trace of every over-provisioning episode and the statistics that later episodes can refer to. An episode typically starts at the event where the Interface Agent flags a job for potential over-provisioning, or the Monitoring Agent detects a consistent mismatch between a job's resource usage and its requests and flags the job likewise.

Multiple actions are available at every vertex. The Interface Agent can flag a job/deployment for potential over-provisioning at workload creation, forward a source code scanning request to the Planner Agent, or coarsely patch the job/deployment. The Planner Agent can retrieve the workload's current status from the Monitoring Agent, obtain the workload's declarations and details through its planning tool, recursively scan the source code of jobs/deployments/pods/containers down to the desired depth, and apply fine-grained patches to a pod's compute resource requests and limits through the K8s APIs. The Monitoring Agent can write custom Prometheus queries into the PromQL cache to poll specific nodes or pods periodically and verify their status changes, observe longer, or forward a verified change to the other agents.

An episode is a path $\sigma_0, \ldots, \sigma_T$ taken by actions $a_0, \ldots, a_{T-1}$ from a detected deviation to a verified resolution, as Figure~\ref{fig:graphsearch} traces. Along the path, the objective of \S\ref{sec:mot-problem} decomposes into per-action changes, and the search maximizes their sum:
\begin{equation}
\max\nolimits_{\pi}\ \sum\limits_{t=0}^{T-1}\left[\, w_H\,\Delta_t H - w_E\,\Delta_t E\,\right]\ \ \text{s.t.}\ \ \mathrm{solved}(\sigma_T)
\label{eq:path-objective}
\end{equation}
where $\pi$ is the policy, $\Delta_t H$ and $\Delta_t E$ are the throughput and energy changes that $a_t$ produces at $\sigma_t$, with completions counted as in Equation~\ref{eq:throughput} and power integrated as in Equation~\ref{eq:energy} over each trigger event interval, and $w_H$ and $w_E$ are the positive weights that combine the throughput and energy objectives into a single scalar. The Control Agent drives $\pi$ by taking one edge per trigger, ranking the available actions by the changes recorded in previous evidence.

State-action pairs with the same trigger event type and similar cluster states share evidence. Each cluster state snapshot is bucketed across multiple dimensions: pod requests and limits, utilization, throughput margin, and node power. The per-dimension resolutions separate states that should be treated differently and merge those whose observed metrics are statistically alike. At each vertex, the Control Agent scores the available actions, rewarding higher throughput margin, lower node power, and lower over-provisioning gap, charging the token overhead of the four agents, and adding an exploration bonus for actions tried few times:
\begin{equation}
\begin{split}
\mathrm{score}(a) &= w_H\,\Delta\bar{H}(a) - w_E\,\Delta\bar{E}(a) - w_G\,\Delta\bar{G}(a)\\
&\quad {} - w_K\,\bar{K}(a) + \alpha\sqrt{\ln(N+1)/(n_a+1)}
\end{split}
\label{eq:action-score}
\end{equation}
where $\Delta\bar{H}$, $\Delta\bar{E}$, and $\Delta\bar{G}$ are running means of the changes in job completion throughput, node power, and over-provisioning gap; $\bar{K}$ is the token overhead of all four agents' LLM inferences; $n_a$ and $N$ count visits to $(\sigma,a)$ and to its state $\sigma$. The last term is the confidence radius of the running means~\cite{ucb1}. In our experiments, we set $w_H=w_E=w_G=\alpha=1.0$ and $w_K=0.001$.

The graph search steering algorithm is LLM-driven and learning-based, as in Algorithm~\ref{alg:steering}. An action is evaluated one trigger event later, when its consequence is measurable: the change updates the running mean and visit count of its state-action pair, and later episodes inherit a ranking refined by all previous ones. At each trigger event, the LLM turns one of the ranked actions into the next tool call. The episode ends with the verified resolution.

\begin{algorithm}[t]
\small
\caption{Agentic event graph steering of one episode}
\label{alg:steering}
\begin{algorithmic}[1]
\REQUIRE deviation snapshot $s_0$; graph collection $G$
\ENSURE a solved path $\sigma_0, \ldots, \sigma_T$
\STATE $\sigma_0 \gets \mathrm{bucket}(s_0)$; save $s_0$ in vertex $\sigma_0$ of $G$; $t \gets 0$
\WHILE{$\neg\,\mathrm{solved}(\sigma_t)$}
  \STATE rank actions at $\sigma_t$ by $\mathrm{score}(a)$
  \STATE the LLM picks an action $a_t$ and executes it as a tool call
  \STATE the next trigger delivers cluster snapshot $s_{t+1}$
  \STATE $\sigma_{t+1} \gets \mathrm{bucket}(s_{t+1})$; save $s_{t+1}$ in vertex $\sigma_{t+1}$
  \STATE update $(\sigma_t, a_t)$ statistics from $s_t$ to $s_{t+1}$; $t \gets t+1$
\ENDWHILE
\end{algorithmic}
\end{algorithm}

%% file: appendix/appendix_powercycle.tex
\section{Throughput and Energy Overhead of Node Power-State Control}
\label{app:powercycle}

Our power-aware experimental setup measures the throughput and energy overheads of every real node-level power-state change, making our results strong, realistic, and convincing. Each window covers a worker node's full service interruption: to enter a low-power state (S3 through S5), it runs from the K8s worker drain instruction to the moment the bare-metal server reaches that suspend or shutdown state with no further observable power change; to wake back into service, from the IPMI/BMC power-on command to the node reporting \texttt{Ready} to the K8s control plane. Every latency in those windows is real: workload and kube-system pods drain, sleep and wake, shutdown and power-on, K8s node join, and user workload startup all occur exactly as in production. While the node is in the K8s cluster, Kepler~\cite{kepler} provides high-resolution node- and pod-level energy counters; once it leaves the K8s cluster, each server's BMC (an always-on management processor, reachable through its dedicated Ethernet port, whose few watts sit inside every power reading it reports) takes over and samples total node power at 1\,Hz. Kepler and IPMI/BMC cross-validate and agree within a few percent at active idle ($\sim$1.340 versus $\sim$1.315\,kW). Our Supermicro servers show no measurable power saving in S3 or S4, the master node never sleeps, and the Control Agent selects only S5 shutdown and power-on during our experiments.

\begin{figure}[t]
  \centering
  \includegraphics[width=\linewidth]{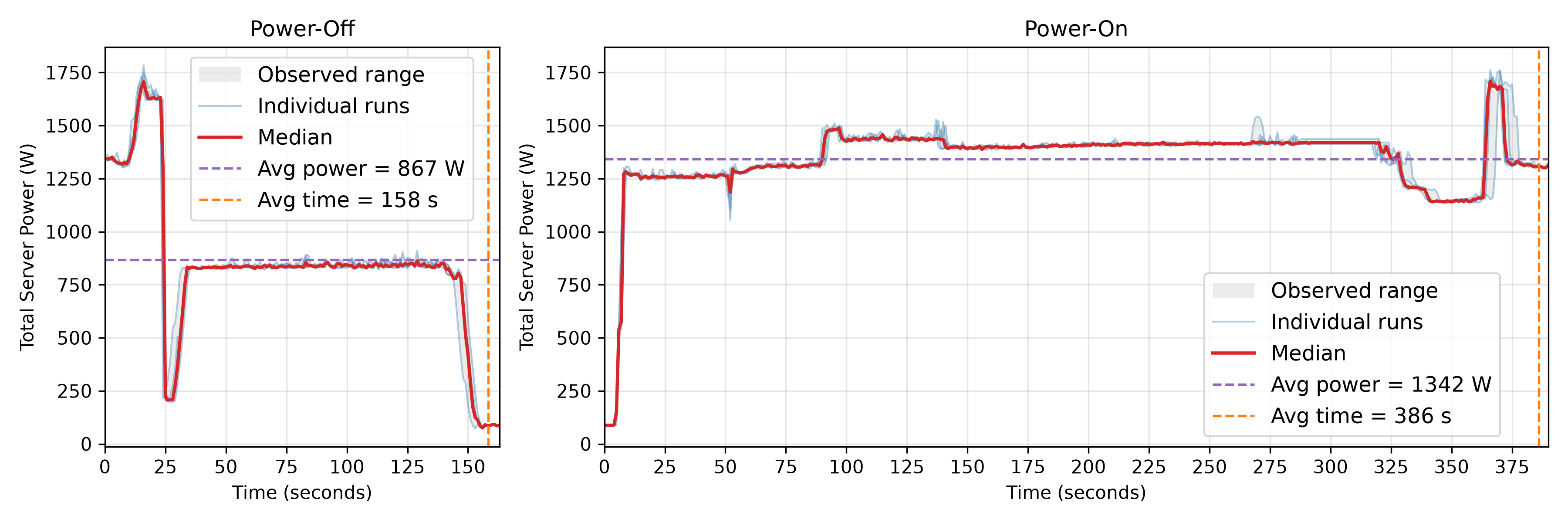}
  \caption{Power-state transition traces of a Supermicro SYS-420GP-TNAR+ 8xA100 server. Left: power-off of a server from the K8s worker drain instruction to the power-off state. Right: power-on from the IPMI/BMC command until the node reports \texttt{Ready} as a K8s worker.}
  \label{fig:power-trend}
\end{figure}

To characterize the throughput and energy overhead of a worker shutdown and power-on, we ran each transition five times and collected latency-power traces, as in Figure~\ref{fig:power-trend}. The left panel shows power-off and the right panel shows power-on; the red line is the median of five repetitions, and the light blue lines are individual runs. In the power-off panel, the median leaves the $\sim$1{,}315\,W idle level, spikes near 1{,}700\,W within the first 20 seconds, dips to $\sim$250\,W, holds around 850\,W, and settles at the $\sim$88\,W off level after $\sim$158\,s, at an average power of $\sim$867\,W ($\sim$0.04\,kWh). In the power-on panel, the median rises from that $\sim$88\,W level to about 1{,}250\,W for firmware and OS boot, climbs to roughly 1{,}400\,W, peaks again near 1{,}700\,W, and returns to the $\sim$1{,}315\,W idle level after $\sim$386\,s, at an average power of $\sim$1{,}342\,W ($\sim$0.14\,kWh). 

%% file: appendix/appendix_degrade.tex
\section{Graceful Degradation of the Four Agents}
\label{app:degrade}

\papername degrades gracefully when an agent's own LLM inference request fails or times out, so that a slow or unavailable LLM inference backend never stalls the four-agent framework. If the Interface Agent's inference fails, it fails open: the intercepted workload is handed straight to kubectl and created without screening. If the Planner Agent's inference fails, the desired resource prediction times out and it reports the timeout to the Control Agent, leaving the pod at its original size. If the Monitoring Agent's inference fails, its PromQL cache keeps running and continues to report over-provisioned workloads to the Control Agent: the general-purpose monitoring keeps functioning, only newly arrived workloads with unfamiliar usage patterns lose their customized PromQL monitoring. If the Control Agent's inference times out, the shared conversation context still collects the reports streaming in from the three specialists, and only the steering algorithm is skipped. Under extreme user load or an occasional llm-d backend outage, the four-agent system falls back to this minimum functionality, keeping workload admission, K8s cluster monitoring, and multi-agent report aggregation alive, and resumes full LLM-driven optimization as soon as the backend recovers.

%% file: appendix/appendix_future.tex
\section{Limitations and Future Work}
\label{sec:future}

Every result in this paper is measured on the three-node heterogeneous llm-d cluster of \S\ref{sec:eval-setup}, across six workloads, three load tiers, and three repetitions, with direct node-level and pod-level power metering. The claims hold exactly within these conditions, with the following limitations:

Our three-node cluster is the largest that supports accurate power metering within a reasonable budget. The testbed has three nodes and 18 NVIDIA A100 GPUs. Accurate node-level and pod-level power monitoring comes from root access on every bare-metal machine, which no virtual machine can provide. Renting these three bare-metal nodes on public cloud costs roughly \$1{,}000 per day. The expensive hardware reduces development and debugging time for our four-agent framework, the duration of each experiment, the number of repetitions for statistical significance, and the size of our K8s cluster. We leave scalability analysis on much larger clusters as future work.

Our four-agent design assumes that workloads expose their artifacts for reading. The Planner Agent traces container images, source code, config YAML, and LLM prompts through a workload's definitions down as deep as its artifacts go. Some users share every artifact, some keep their source proprietary, and some encrypt workloads at various levels. Unlike coding agents that buy LLM inference tokens from OpenAI's ChatGPT or Anthropic's Claude APIs, \papername keeps its reading entirely inside the K8s GPU cluster: all four agents run in a dedicated namespace and never record user source code on any external server. Workloads under confidential computing expose minimal source code, and we leave supporting these workloads as future work.